\documentclass[
    aip,
    jcp,
    reprint,
    floatfix
]{revtex4-2}

\usepackage{graphicx}
\usepackage{bm}
\usepackage{physics}
\usepackage{xcolor}
\usepackage{hyperref}
\hypersetup{colorlinks=true,linkcolor=blue!50!black,citecolor=blue!50!black,urlcolor=blue!50!black}
\usepackage{tikz}
\usetikzlibrary{positioning,calc,arrows.meta}
\newcommand{\T}{\mathsf{T}}
\newcommand{\Hpsi}{\hat{H}_\text{eff}\ket{\psi}}

\begin{document}

\title{
  When the Code Writes Itself: AI Agents Are Reshaping the Development of Complex Software in Quantum Chemistry
}

\newcommand{\ETH}{ETH Z{\"u}rich, Department of Chemistry and Applied Biosciences, Vladimir-Prelog-Weg 2,
8093 Z{\"u}rich, Switzerland}

\author{Kalman Szenes}
\affiliation{\ETH}
\author{Markus Reiher}
\affiliation{\ETH}

\begin{abstract}
Autonomous artificial intelligence (AI) agents are rapidly changing how scientific research and software are produced.
We present VibeMaquis, an open-source, spin-adapted, and GPU-accelerated density matrix renormalization group (DMRG) program for quantum chemistry written entirely by AI agents.
Guided by domain expertise with comparatively little effort, the agents built the package from scratch in a few months, a task that has traditionally required years of dedicated development.
In our measurements on standard benchmark systems, executed on a single node with four GH200 GPUs, VibeMaquis is several times faster than other open-source 
multi-GPU DMRG programs and more than an order of magnitude faster than the a CPU alternative executed on 1024 cores.
Finally, we discuss what this new mode of software development, prompted by a domain expert and facilitated by AI agents, implies for the future quantum chemical software development and the training of domain experts.
\end{abstract}

\maketitle

\section{Introduction}

Until very recently, quantum chemistry has made progress by a combination of method development~\cite{Kohn_1999,Pople_1999,Hohenberg_1964,Kohn_1965,Raghavachari_1989,White_1999} and algorithmic advances~\cite{Davidson_1975,Pulay_1980,Pulay_1982,Host_2008,Beebe_1977,Pedersen2024Jan,Riplinger_2013,Scuseria_1988},
paired with high-performance implementations entailing strenuous performance tuning~\cite{Ufimtsev_2008,DePrince_2011,Solomonik_2014,GyeviNagy_2020,Menczer_2024_DGX,Valeev_Libint,Sun_2015,Shayit_2025,Hirata_2003,Stocks_2024},
often appearing decades after a method was first presented.
Such implementations typically required years of sustained effort from many researchers.
Even once such an implementation was established, it usually remained confined to a single research code, and broader adoption had to wait until the method was re-implemented in a widely used quantum chemistry package~\cite {Krylov_2018,Lehtola_2023}.

This picture changed abruptly in 2026, when artificial intelligence (AI) agents upended the research landscape, including quantum chemistry.
The shift began in software engineering, where agentic coding with tools such as Claude Code, paired with the latest AI models, could successfully write, execute, and debug code autonomously, drastically shortening development cycles.
Their capabilities, when given sufficient context about some task and the desired outcome, far outpace that of any single individual.
As their proficiency grew, researchers soon applied them beyond software, and agents have since made substantive contributions across theoretical disciplines.
The most prominent example came in early October, when OpenAI released 722 AI-generated mathematics papers at once~\cite{OpenAI_2026_MathRepo}, raising concerns about the future of mathematical research and the role of human mathematicians—an event some have dubbed the \textit{Mathocalypse}~\cite{Aaronson_2026}.
AI agents are also making substantial progress on the Millennium Prize Problems, widely regarded as among the greatest challenges in mathematics, with several reportedly partially or fully solved~\cite{OpenAI_2026_NS,Alpoge_2026_NS,LeanFRO_2026_RH,YangMills_2026}.
Many of these solutions are accompanied by machine-checked proofs in formal languages such as Lean~\cite{deMoura_2021}.
While these proofs establish correctness, they do not necessarily convey the underlying mathematical insights to human readers.

In quantum chemistry, we have seen a steady adoption of these tools for automating calculations~\cite{Zou_2025,Zhang_2026,Hu_2026,Lee_2026}, developing new density functionals~\cite{Duston_2026}, 
generating task-specific programs on demand~\cite{Han_2026}, optimizing existing codes~\cite{Chow_2026}, and developing new programs~\cite{Peintinger_2026,Xu_2026}---as also demonstrated in the present work.
A prominent example is Libxc~\cite{Lehtola_2018}, the ubiquitous library of density functionals~\cite{Mardirossian_2017} used by most quantum chemistry packages, which recently used AI agents to replace its code generation, previously dependent on the proprietary computer algebra system Maple~\cite{Maple}, with a pipeline based on the Python library SymPy~\cite{Meurer_2017}, adding arbitrary-precision reference checks and numerical-stability fixes in the process, with roughly 60\% of its commits since May 2026 attributed, at least in part, to Claude, according to the Libxc repository.

In this manuscript, we present VibeMaquis, a spin-adapted and GPU-accelerated density matrix renormalization group (DMRG)~\cite{White_1992,Baiardi_2020,Ma_2022} program for electronic structure theory written entirely by AI agents.
Its name derives from \textit{vibecoding}~\cite{Karpathy_2025}, the colloquial term for this novel programming paradigm.
An efficient implementation of DMRG, particularly in its spin-adapted form, is a major undertaking in quantum chemistry that has typically required years of dedicated work by experienced developers~\cite{Szalay_2015,Brabec_2021,Sharma_2012,Wouters_2014,Keller_2016,Zhai_2023}.
By contrast, VibeMaquis was written from scratch by AI agents in a few months under the guidance of domain experts.
In addition to discussing the establishment of the new implementation and presenting its performance, we will discuss the broader impact that AI agents will have on software development in quantum chemistry and how we need to change the training of the new generation of theoretical chemists, shifting from efficient programmers to skillful prompters.

The manuscript is organized as follows.
Section~\ref{sec:methods} briefly reviews the DMRG formalism and describes the implementation of VibeMaquis, together with the agentic workflow used to develop it.
Section~\ref{sec:results}
benchmarks its performance against state-of-the-art DMRG calculations on standard systems, and then discusses what agent-driven development implies for quantum chemistry, in particular for open- and closed-source packages and the communities that maintain them.

\section{Theory and Computational Methods}\label{sec:methods}

\subsection{DMRG Introduction}

We briefly summarize the key features of DMRG relevant to this work, which are covered in more detail in several reviews~\cite{Schollwoeck_2005,Schollwoeck_2011,Chan_2011,Baiardi_2020}.
In DMRG, the wavefunction ansatz consists of a one-dimensional tensor network called a \textit{matrix product state} (MPS)~\cite{Ostlund_1995}
\begin{equation}
    \ket{\Psi} = \sum_{\sigma}\sum_{\alpha}
M_{\alpha_1}^{\sigma_1}
M_{\alpha_1,\alpha_2}^{\sigma_2}
\cdots
M_{\alpha_{L-1}}^{\sigma_L}
\ket{\sigma_1\sigma_2\cdots\sigma_L}.
\end{equation}
We focus on the application of this ansatz to electronic structure theory, but note that the principles also apply to other variants such as vibrational~\cite{Baiardi_2017}
and vibronic DMRG~\cite{Ren_2018,Xie_2019,Barandun_2026}.
In its spin-adapted form~\cite{Zgid_2008,Sharma_2012,Wouters_2014,Keller_2016}, 
the physical dimension $\sigma_i \in \{0, 1, 2\}$ describes the occupancy of orbital $i$.
The extent of the auxiliary indices $\alpha_i$ is a tunable parameter that determines the expressivity and accuracy of the ansatz, converging to the exact solution in the limit $\alpha_{i} \rightarrow \infty$, and is referred to as the \textit{bond dimension}.

In its \textit{two-site} variant~\cite{White_1993}, DMRG proceeds in sweeps, in which the MPS tensors of two neighboring sites are combined, and the Hamiltonian is projected onto the space they span.
The Hamiltonian is partitioned accordingly
\begin{equation}\label{eq:ham-terms}
    \hat{H} = \sum_k c_k \hat{O}_L^{(k)} \otimes \hat{o}_l^{(k)} \otimes \hat{o}_r^{(k)} \otimes \hat{O}^{(k)}_R
\end{equation}
with the operators grouped into the left $\hat{O}_L$ and right $\hat{O}_R$ boundaries, and $\hat{o}_l, \hat{o}_r$ site operators.
The normal and complementary operator formalism~\cite{Xiang_1996,Chan_2002} keeps this factorization efficient by absorbing the two-electron integrals into complementary operators, which significantly reduces the number of terms $k$ per bond.
Once spin-adapted, these operators become spin tensor operators, and each term acquires additional spin-recoupling coefficients~\cite{McCulloch_2002,Sharma_2012,Wouters_2014}.

\begin{figure}[htb]
\centering
\includegraphics[width=\linewidth]{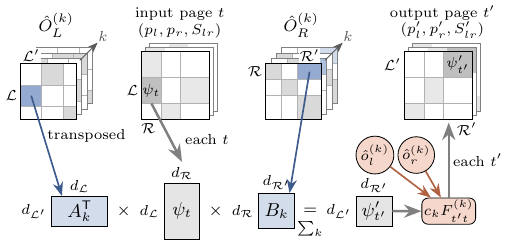}
\caption{
  Action of the effective Hamiltonian $\hat H_\text{eff}$, built from the terms of Eq.~(\ref{eq:ham-terms}), on the two-site wavefunction, highlighting a single term $k$.
  The wavefunction is split into tiles labeled by
$t=(p_l,p_r,S_{lr})$ (left and right site occupations $p_l, p_r$ and their coupled spin $S_{lr}$), each a block-sparse grid over the left and right
symmetry sectors $\mathcal{L}$, $\mathcal{R}$ with multiplet dimensions $d_{\mathcal{L}}$, $d_{\mathcal{R}}$.
The boundary operators are stacks with one layer per term $k$.
Their blocks $A_k=\hat O_L^{(k)}[\mathcal{L}\to\mathcal{L}']$ and $B_k=\hat O_R^{(k)}[\mathcal{R}\to\mathcal{R}']$ map $\psi_t$ to the output
tile $\psi'_{t'}$ via $A_k^{\T}\psi_t B_k$, scaled by $c_kF^{(k)}_{t't}$ from the site operators $\hat o_l^{(k)}$,
$\hat o_r^{(k)}$ and the spin coupling, and summed over $k$.
}
\label{fig:qn-hv}
\end{figure}

The Hamiltonian projected onto the space spanned by the two sites and their environment results in an effective Hamiltonian $\hat{H}_\text{eff}$, which can be diagonalized using a sparse eigensolver such as the Davidson method~\cite{Davidson_1975}.
The core computation consists of a matrix-vector product 
\begin{equation}\label{eq:matvec-intro}
    \ket{\psi' } = \hat{H}_\text{eff} \ket{\psi}.
\end{equation}
Exploiting the properties of the system, such as particle number, spin, and point group symmetries, the operators and wavefunction decompose into block-sparse symmetry blocks~\cite{McCulloch_2002,Singh_2011,Singh_2012}.
The matrix-vector product in Eq.~(\ref{eq:matvec-intro}) reduces to a series of dense matrix multiplications over compatible symmetry sectors~\cite{Hager_2004}
\begin{equation}\label{eq:hv-gemm}
    \psi' \leftarrow \psi' + \sum_k A_k^T \psi B_k,
\end{equation}
as depicted in Fig.~\ref{fig:qn-hv}.
For each term $k$, the boundary blocks $A_k$ and $B_k$ act on a wavefunction tile $\psi_t$ from the left and right.
The result is weighted by the site-operator and spin-coupling factor $c_kF^{(k)}_{t't}$ before being accumulated into the output tile $\psi'_{t'}$.
Because the symmetry sectors are often small and vary in shape, the product consists of many small, irregular GEMMs, which is the main challenge for efficient GPU execution.

After the Davidson solver has converged, the two-site tensor is split by a singular value decomposition (SVD) into two single-site tensors, keeping only the largest singular values up to the bond dimension.
The boundary operators are then \textit{renormalized} by absorbing the newly optimized site.

\subsection{Implementation}
\begin{figure}[htb]
\centering
\includegraphics[width=\linewidth]{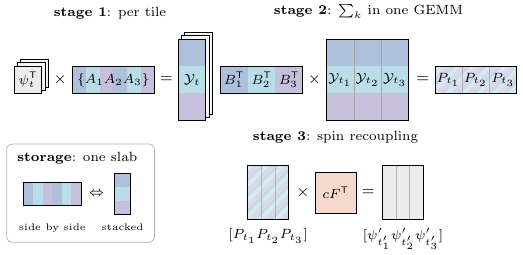}
\caption{Application of $\hat H_\text{eff}$ to $\ket{\psi}$ in three stages of batched GEMMs.
A slab $\{A_1A_2A_3\}$ stores the blocks of all terms $k$ for one pair of symmetry sectors with interleaved columns, so that it can be read side by side or stacked, as shown in the inset.
Stage~1 applies all left blocks $A_k$ to a tile $t$ in one GEMM, giving $\mathcal{Y}_t$.
Stage~2 processes several tiles at once and reads the right blocks stacked, so that the sum over $k$ becomes the inner dimension of one GEMM, giving the partials $P_t$.
Stage~3 reads each partial $P_t$ as one column, applies the spin-recoupling factors $c_kF^{(k)}_{t't}$ and accumulates the output tiles $\psi'_{t'}$ of each pair of output sectors.
Depth in stage~1 denotes one GEMM per tile, issued as one batched call.}
\label{fig:batched}
\end{figure}

\paragraph{Batched GEMM}
The cost of each $\Hpsi$ application in Eq.~(\ref{eq:matvec-intro}), and hence of the Davidson solver, is dominated by the two matrix multiplications per term from Eq.~(\ref{eq:hv-gemm}), which must be repeated over many pairs of compatible symmetry sectors.
Following Ref.~\citenum{Menczer_2024}, the blocks $A_k$ of all terms $k$ that connect a given pair of symmetry sectors are stored in one contiguous array, a \textit{slab}, with their columns interleaved (see the storage inset of Fig.~\ref{fig:batched}), and likewise the blocks $B_k$.
As a result, contracting a wavefunction tile $\psi_t$ with all terms that connect a given input and output tile reduces to just two matrix multiplications.
Since such contractions arise for many pairs of quantum number sectors, we group those of equal shape into pointer-batched \texttt{batchedGEMM} calls of the vendor BLAS library~\cite{Elwasif_2018,Xiang_2024,Menczer_2025}, as depicted in Fig.~\ref{fig:batched}.
In the first stage, a single GEMM per tile applies all left operator blocks at once, since their columns are stored interleaved in one contiguous slab.
In the second stage, the right operator slab is read as a vertical stack, so that the sum over terms $k$ is carried out inside a single GEMM, as its inner dimension.
In the third stage, GEMMs apply the spin-recoupling factors $c_kF^{(k)}_{t't}$ and accumulate the result into the output tiles.
Within each stage, all GEMMs of equal shape are issued as one pointer-batched call, which keeps the GPU saturated despite the small size of the individual matrices.

\paragraph{Static Distribution}
To use several GPUs, the terms $k$ of Eq.~\ref{eq:hv-gemm} must be divided among the devices, together with the boundary operator blocks $A_k$ and $B_k$ that each term requires, as in earlier operator-parallel ab initio DMRG implementations~\cite{Chan_2004,Zhai_2021}.
Existing GPU-accelerated DMRG programs for quantum chemistry approach this problem in different ways. 
Menczer and Legeza, whose hybrid CPU–multi-GPU implementations exploit U(1)~\cite{Menczer_2025} and SU(2)~\cite{Menczer_2024} symmetries and reach a quarter of a petaFLOPS on a single DGX-H100 node~\cite{Menczer_2024_DGX}, schedule the terms dynamically at run time~\cite{Menczer_2025}.
Their software, however, is not publicly available.
Open-source alternatives are FOCUS~\cite{Xiang_2024} and exa-dmrg~\cite{Langkabel_2026}, the latter released while this manuscript was being completed.
FOCUS distributes the work statically, assigning each operator, together with the terms that use it, to a fixed GPU by a round-robin rule on its orbital indices.
VibeMaquis likewise keeps the assignment fixed during the Davidson iterations, but recomputes it at every bond by splitting the terms $k$ into contiguous ranges of equal FLOP count.
The slabs of the boundary operators $\hat{O}_{L/R}$ are themselves sliced over the GPUs into parts of equal size, and the operands a GPU's range needs from other slices are copied to it while the bond is prepared.
This allows the Davidson iterations to read only operator data held locally on each device.

Each GPU stores and updates only its part of the Davidson vectors.
In every $\Hpsi$ application, the input vector is gathered on each device with \texttt{AllGather}, each GPU executes its GEMMs, and the partial outputs are returned to the GPUs that own them with \texttt{ReduceScatter}, using NVIDIA's Collective Communication Library (NCCL).
Inner products between Davidson vectors are evaluated with cuBLAS on each GPU's segment and summed on the host.
Only the small projected eigenproblem is solved on the host with LAPACK, while all vector updates remain on the GPUs.
Since this operation is repeated in every Davidson iteration, the GEMMs of each GPU are captured once per bond as a CUDA graph and replayed to mitigate kernel launch overhead.
The boundary renormalization after the SVD is distributed in the same manner, with its own split of the work into equal FLOP shares.

\paragraph{Boundary and Spilling}
After the SVD, each GPU renormalizes the boundary operators of its own range with the new site, and the partial sums are reduced to their owners with NCCL.
The weighted operator sums are also formed on the GPU.
The new boundary therefore stays on the GPUs, and the next bond gathers its operators directly from the owning GPUs, without a round trip through host memory.
Only the boundaries kept for the reverse sweep leave the GPUs.
They are reduced to the operators that the next $\Hpsi$ reads, and of each pair of mutually adjoint operators, only one is stored, while the other is built on the fly by transposition and rescaling by the SU(2) and normalization factors.
These reduced boundaries are then copied to host memory up to a user-set budget, beyond which they spill to local files.
Both copies run in the background, and on the way back one boundary is read ahead, and the adjoints are rebuilt on the GPU.
With this, the boundary step only takes 5\% of a sweep for large systems (see Fig.~\ref{fig:step-phases}).

\paragraph{Package Features}
VibeMaquis is a multi-GPU DMRG package written in modern C++20 with a convenient Python frontend.
Currently, it exploits spin and point group symmetry, while support for U(1) symmetry will be added in the future.
It has been optimized for execution on NVIDIA GPUs with an extension to AMD hardware planned.
The GPU code relies on existing CUDA libraries such as cuBLAS and cuSolver as well as the CUB library of parallel primitives for a few custom kernels. 
It also has a CPU backend, which is unoptimized and is intended primarily for development purposes.
Besides ground states, VibeMaquis can optimize excited states, either simultaneously with a state-averaged Davidson solver~\cite{White_1993} or sequentially by searching in the orthogonal complement of converged lower states.
Once optimized, various properties can be extracted from the MPS wavefunction, including up to three-body (transition) reduced density matrix (RDMs) elements and quantum-information measures of orbital entanglement, namely the one- and two-orbital entropies and their derived quantities~\cite{Legeza_2003,Boguslawski_2012}.
These are particularly useful for optimizing orbital ordering via the Fiedler vector~\cite{Barcza_2011} or selecting active spaces using threshold diagrams through AutoCAS~\cite{Stein_2016,Stein_2019}.
Through an interface to PySCF~\cite{Sun_2026}, VibeMaquis can also serve as an approximate active-space solver in CASCI and CASSCF~\cite{Roos_1980} calculations.
Calculations are defined either through the Python interface or via a TOML input file, and their results are written to an easily parsable YAML file, with larger data such as RDMs stored in the HDF5 file format.
The MPS can also be checkpointed to HDF5 after every sweep, so that interrupted calculations can be resumed and converged states can serve as initial guesses for new runs.
The Wigner symbols required for spin adaptation are provided by the recently published wignernj library~\cite{Lehtola_2026}.

\subsection{Agentic Development}

\begin{figure}[htb]
    \centering
    \includegraphics[width=\linewidth]{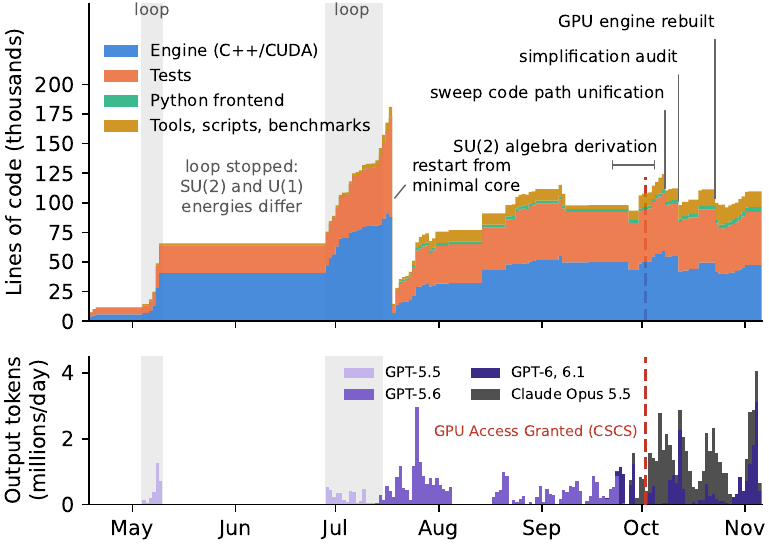}
    \caption{Development history of VibeMaquis.
  Top: lines of code by part of the repository, excluding documentation, with labels marking the authors' major interventions.
  Bottom: output tokens per day of each model, as recorded by the agent harnesses.
  Grey shading marks the days on which the autonomous loop ran.}
    \label{fig:loc}
\end{figure}

This project began as an effort to modernize and refactor our earlier QCMaquis~\cite{Keller_2015,Szenes_2025} code base.
A major motivation was to remove the dependency on the legacy ALPS libraries~\cite{Bauer_2011}, which we used extensively throughout the code, including for linear algebra operations, and which had become increasingly difficult to maintain.
Since ALPS was deeply intertwined within the code, it soon became clear that rewriting the core would be quicker than replacing ALPS piece by piece.
Over the past six months, with most of the development taking place since August, a series of AI agents has written a new DMRG program for electronic structure from scratch.
Figure~\ref{fig:loc} shows how the number of lines of code evolved over the course of the project, together with the AI models used at each stage of development.
Over the whole project, the agents produced over 90 million output tokens, first with GPT-5.5 and GPT-5.6 and, from October onwards, mainly with GPT-6.1 and Claude Opus 5.5.

Initially, a fully automated \textit{Ralph} loop~\cite{Huntley_2025} was attempted, in which an agent is restarted continuously with a fresh context on the same prompt that was run using OpenAI models in a customized version of the Pi agent harness~\cite{Zechner_2025_Pi}.
To start, an extensive plan was developed with concrete milestones that the agent could work on.
This was fed into a continuous loop that starts a fresh agent, asks it to pick off the next open task from the plan and tackle it.
It can then return a series of outcomes: done, skipped, blocked (missing prerequisite) or invalidated (premise false).
The loop needed to be repeatedly adapted in response to its failures.
When it stalled on blockers, a plan-rescue pass was added that split blocked tasks into smaller prerequisites.
However, this quickly degenerated into patchwork: challenging tasks were repeatedly split into smaller ones, each attempting to recover from the failures of the previous attempt.
For instance, one of the major challenges was deriving the proper SU(2) algebra, and the code base ballooned to over 180k lines, almost half of them tests, while the 2U(1) and SU(2) codes still disagreed.

At this point, the autonomous loop approach was abandoned, and the project was restarted from the part of the code base worth keeping, just over 10k lines, including about 6k lines of engine code that already reproduced FCI energies for small active spaces.
From this point onwards, the code was developed under supervision, initially via a Telegram chatbot, and then using the Orca agent development environment~\cite{Stably_2026_Orca} (not to be confused with the ORCA quantum chemistry package~\cite{Neese_2020}).
Features were then added back one by one, each developed in its own isolated git worktree and reviewed by a second agent before merging:
excited states, reduced density matrices, the Python and PySCF
interface, and a first benchmarked GPU engine.
Instead of writing detailed plans, we now set goals and constraints, assessed the measurements, and rejected designs that did not meet them.
In this supervised phase, the code evolved from a CPU prototype into a multi-node GPU code.
It grew again, but stayed below 125k lines, as we regularly had the agents consolidate the code and remove duplication.

Three subsequent interventions had a particularly significant impact on the development of the code.
First, the SU(2) algebra was rederived from the published formalism~\cite{McCulloch_2002,Sharma_2012,Keller_2016} with SymPy~\cite{Meurer_2017}, using QCMaquis conventions, in the spirit of recent efforts to formalize mathematics in Lean.
Each constant was derived in at least two independent ways that had to agree, so that errors in phases or conventions surfaced before implementation, and the code's SU(2) constants are now generated from this derivation.
Second, various failures at large bond dimension had been fixed one at a time, each with a new special case, until the code carried several parallel implementations of the same steps: four separate sweep loops, two Davidson solvers, and completely disjoint CPU and GPU routes.
Audits by independent agents identified these duplicates, and consolidating them into one path removed about 32k lines.
Third, the GPU engine was rebuilt from the ground up: each part of the new design was first proved in a miniapp, under constraints set by the author (only vendor GEMM libraries, the host
off the critical path, one process per node to avoid duplicated host memory), and, only once performance and generalizability were proven, replaced the production engine.
Throughout, decisions that had to outlast a single session were written down as rules for the agents.
Performance was a central goal of this project, and the agents proved remarkably effective at optimizing code.
Once the low-hanging fruit had been picked, however, they tended to settle for conservative micro-optimizations.
This has multiple drawbacks.
First, the agent tends to specialize the algorithm to the platform that it is currently benchmarking on, preventing its portability to other systems.
Second, this makes it stray away from structural redesigns that might be necessary.
Encouraging the agent to attempt radical ideas that might not immediately pay off helps escape these local minima.
Moreover, performance optimization has no natural end point, and each further step yields smaller gains.
An effective strategy was to first let the agent optimize a routine without regard for maintainability or generality, and then to use the runtime it reached as a target for a clean, maintainable implementation.

One additional observation of the code distribution from Fig.~\ref{fig:loc} is that useful source only comprises a minority of the overall code base.
Indeed, more than half of it is dedicated to testing, derivation and benchmarking tooling, and miniapps.
This reflects the central role of validation.
In scientific computing, test coverage is typically of low priority, and much of the knowledge needed to assume correctness exists only implicitly in the developer's mind.
Code written by agents lacks this implicit knowledge, so we substantially expanded both the test suite, achieving over 90\% lines of code tested, and the accuracy benchmarks against reference energies.
Fortunately, converged DMRG energies are straightforward to validate, both against FCI for small active spaces and against other DMRG codes, as we report in Sec.~\ref{sec:validation}.

\section{Results and Discussion}\label{sec:results}
In this section, we begin by validating the accuracy of VibeMaquis, then describe the computational setup and assess its performance.
We analyze its strong scaling across GPUs and the breakdown of a sweep into its phases, and compare both its throughput and its time-to-solution against other DMRG implementations.

\subsection{Validation}\label{sec:validation}
As the authors did not write or systematically review the VibeMaquis code themselves, confidence in its correctness must be established through other means.
The program was treated, instead, as a black box, and its results were compared against reference energies for a broad set of systems that differ in correlation character.
The set comprises dozens of small active spaces, ranging from weakly correlated molecules near equilibrium, through the dissociation curves of H$_2$O and N$_2$, to strongly correlated hydrogen chains and rings and Cr$_2$, together with the $\pi$ systems of benzene and naphthalene and open-shell atoms and transition-metal ions, each at several total spins.
For each, the DMRG energy at an untruncated bond dimension is required to reproduce the PySCF FCI energy to within $10^{-8}$\,E$_h$ and never to lie below it, due to its variational nature.
For active spaces beyond the reach of FCI, we compared converged energies at various bond dimensions with those of other DMRG programs and have found agreement whenever the calculations converged to the same local minimum.

\subsection{Computational Details}

\paragraph{DMRG Settings}
For all calculations presented in this manuscript, spin adaptation was employed, and a Davidson convergence threshold of $10^{-5}$\,E$_h$ was chosen.
Each computation is preceded by a small $D=512$ run that determines the orbital order by Fiedler ordering~\cite{Barcza_2011}, then this fixed order was fed into each program.
Additionally, a few warmup sweeps were performed to increase the bond dimension to the desired value before measuring timings.
Note that, since FOCUS counts a round trip as a sweep, its times are normalized to one traversal of the chain.
We also compare with exa-dmrg~\cite{Langkabel_2026}, which, according to its commit history, was likewise developed to a large extent with the assistance of AI coding agents.
The exa-dmrg timings were configured with its built-in profiling and with its out-of-core option enabled (\texttt{ooc=True}), which keeps the operators of the other bonds on disk, enabling the larger bond dimension calculations.

\paragraph{Hardware and Software}
All VibeMaquis, FOCUS~\cite{Xiang_2024} (commit 1563d84), and exa-dmrg~\cite{Langkabel_2026} (commit 9c815d0) runs were executed on a single CSCS Alps node consisting of four NVIDIA GH200 chips containing 384 GB HBM memory and an aggregate of 480 GB of host memory.
VibeMaquis runs as a single process that drives all four GPUs, whereas FOCUS and exa-dmrg run one MPI process per GPU.
All three programs were compiled using CUDA 13.1 and communicate between GPUs through NCCL 2.29.2.
The theoretical peak throughput per GPU of this system is advertised at 67 TFLOP/s.
However, power restrictions limit the observed peak performance to approximately 42 TFLOP/s, consistent with the value reported by CSCS in the TOP500 list~\cite{TOP500_Alps}.
The CPU runs for CheMPS2~\cite{Wouters_2014} v1.8.12
ran on 1024 cores of AMD EPYC 7742 processors, using 16 nodes with one MPI rank and 64 OpenMP threads per node.

\paragraph{Chemical Systems}
The systems studied in this manuscript are standard benchmark systems for DMRG and are listed in Table~\ref{tab:systems}.
\begin{table}[htb]
    \caption{Benchmark systems.}
    \label{tab:systems}
    \begin{tabular}{@{}llll@{}}
        \hline\hline
        System & CAS & State & Integrals \\
        \hline
        N$_2$ & (14e, 28o) & singlet & cc-pVDZ~\cite{Dunning_1989}, $R=1.121$\,\AA \\
        FeMoco & (54e, 54o) & singlet & Reiher et al.~\cite{Reiher_2017} \\
        FeMoco & (113e, 76o) & quartet & Li et al.~\cite{Li_2019} \\
        P450 & (63e, 58o) & sextet & Goings et al.~\cite{Goings_2022} \\
        \hline\hline
    \end{tabular}
\end{table}

\subsection{Performance Benchmarks}

\begin{figure}[htb]
    \centering
    \includegraphics[width=\linewidth]{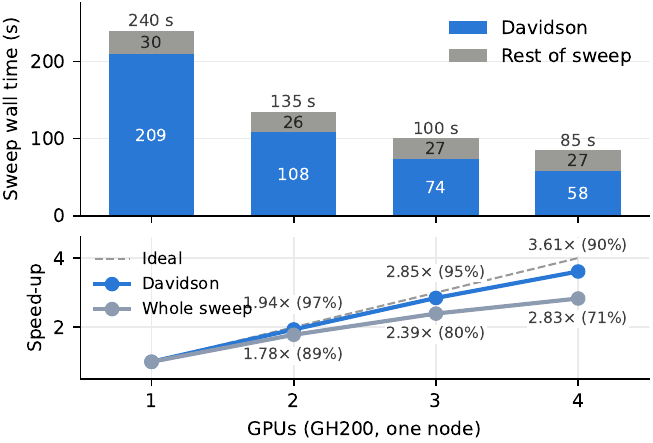}
    \caption{Strong scaling with the number of GPUs for a single warm sweep on FeMoco CAS(54, 54) at D=2048.
    The top panel gives a breakdown of the time spent in the Davidson solver and in the rest of the sweep, while the bottom panel depicts the achieved parallel efficiency.}
    \label{fig:gpu-scaling}
\end{figure}

The strong scaling of our implementation is illustrated in Fig.~\ref{fig:gpu-scaling} for a single sweep ranging from one to four GPUs on a node.
Going from one to four GPUs, the Davidson solver speeds up by a factor of 3.6, which corresponds to a parallel efficiency
\begin{equation}
    \text{parallel efficiency} = \frac{\text{speedup}}{\#\text{GPUs}}
\end{equation}
of 90\%.
The overall sweep exhibits poorer scaling, achieving a speedup of 2.8 and an efficiency of 71\%.
This is due to the remaining steps---host-side planning, the boundary step, and the SVD---which together account for a nearly constant cost of 27\,s per sweep, largely independent of the number of GPUs.

\begin{figure}[htb]
    \centering
    \includegraphics[width=\linewidth]{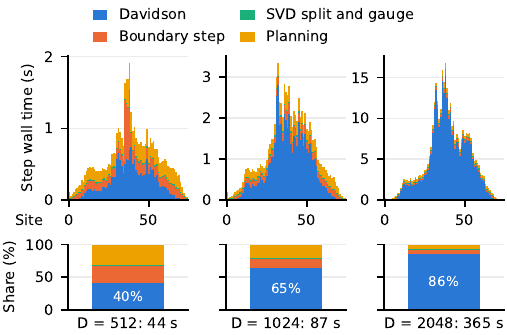}
    \caption{
    Breakdown of the sweep runtime for FeMoco CAS(113e, 76o) at increasing bond dimensions. The top panels show the runtime contributions of individual computational phases at each site, while the bottom panels summarize their relative contributions over the entire sweep.
    }
    \label{fig:step-phases}
\end{figure}

Since the calculation had to fit on a single GPU, the previous benchmark used a modest bond dimension, at which the steps outside the Davidson solver still account for a significant amount of the total computation.
Figure~\ref{fig:step-phases} shows, however, that their share shrinks as the bond dimension is increased.
The timings are broken down into the following phases, listed in the order in which they occur:
\begin{enumerate}
    \item Planning: mostly host computation for building the necessary data structures to feed to the Davidson iteration on the GPU.
    \item Davidson: matrix-free vector application of the local-site problem $\Hpsi$ and its eigenproblem solution.
    \item Site decomposition: SVD and truncation of the two-site tensor into single-site tensors, restoring the isometric gauge.
    \item Boundary: renormalization of the boundary operators with the newly optimized site.
\end{enumerate}
Figure~\ref{fig:step-phases} shows how the balance between these phases shifts with the bond dimension.
At small bond dimensions, the Davidson solver accounts for less than half of a sweep, and planning and the boundary step take up most of the remaining time.
As the bond dimension increases, the computational cost of the Davidson solver grows substantially faster than that of the other phases, dominating the total runtime at $D=2048$.

\begin{figure}[htb]
    \centering
    \includegraphics[width=\linewidth]{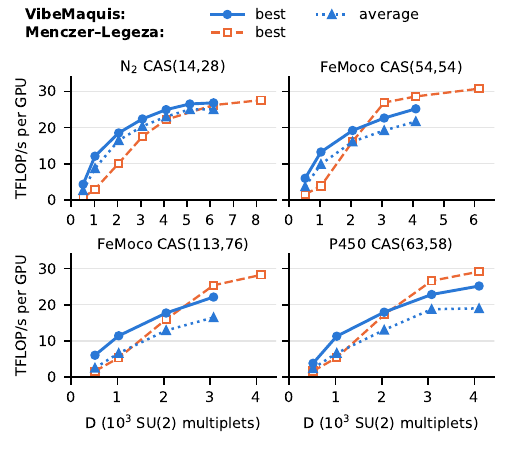}
    \caption{
    Executed $\Hpsi$ FLOP rate per GPU against the bond dimension $D$, for VibeMaquis on four GH200 GPUs and for Menczer--Legeza on a DGX system with eight H100 GPUs, as extracted from Ref.~\citenum{Menczer_2024_DGX}.
Best: the highest rate reached at any bond, comparable to the rate of the most performant segment reported by Menczer--Legeza.
Average: the $\Hpsi$ FLOPs of the timed sweeps divided by their Davidson time, shown for VibeMaquis only.
    }
    \label{fig:tflops-2x2}
\end{figure}

To assess the performance of our application, we compare its floating-point throughput with the results reported by Menczer and Legeza~\cite{Menczer_2024_DGX}, who used an NVIDIA DGX system equipped with eight H100 GPUs.
The closed-source nature of their software and differences in the hardware configurations limit the extent to which a direct comparison is possible.
First, their system comprises eight GPUs, whereas ours comprises four; we therefore normalize the throughput by the number of GPUs.
Second, the GH200 provides substantially higher CPU--GPU bandwidth than the PCIe interconnect of the DGX-H100, giving our host--device transfers an advantage that cannot readily be accounted for.
Finally, the power restrictions imposed on the nodes at CSCS reduce the achievable peak performance by nearly 40\% (from 67 TFLOP/s to 42 TFLOP/s).
Since Menczer and Legeza do not report the empirically measured peak performance of their hardware, it is unclear whether their system is subject to similar limitations.
With these caveats in mind, Fig.~\ref{fig:tflops-2x2} compares our per-GPU throughput with that reported in their study~\cite{Menczer_2024_DGX}.
In addition to the maximum throughput attained during a sweep, as reported by Menczer and Legeza, we report the average throughput, which we consider more representative of the performance a user can expect.
For all systems, the throughput increases rapidly with the bond dimension as the dense blocks grow and the GEMMs become increasingly compute-bound.
At the largest bond dimensions, the throughput at individual bonds reaches nearly two-thirds of the measured hardware peak, approaching the per-GPU rates reported by Menczer and Legeza~\cite{Menczer_2024_DGX}, subject to the limitations of the comparison discussed above.
The average throughput over all Davidson solves in a sweep is somewhat lower, owing to the smaller bond dimensions near the ends of the chain.

\begin{figure*}[htb]
    \centering
    \includegraphics[width=\linewidth]{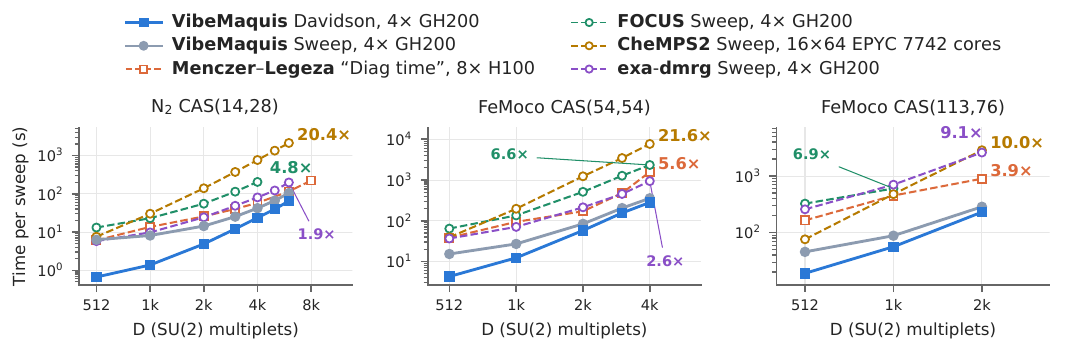}
    \caption{
      Time per sweep against the bond dimension $D$ for N$_2$ CAS(14e, 28o), FeMoco CAS(54e, 54o), and FeMoco CAS(113e, 76o).
      VibeMaquis (solid lines) is compared with FOCUS~\cite{Xiang_2024} and exa-DMRG~\cite{Langkabel_2026} on the same four GH200 GPUs, with CheMPS2~\cite{Wouters_2014} on 1024 CPU cores, and with the published timings of Menczer and Legeza on eight H100 GPUs~\cite{Menczer_2024_DGX} (dashed lines).
      Since Menczer and Legeza only report the time spent in the diagonalization, both the whole-sweep time (circles) and the Davidson time (squares) are shown for VibeMaquis.
      Annotated numbers give the speedup of VibeMaquis over each code at the largest bond dimension both have reached.
      Due to our limited GPU allocation, FOCUS was evaluated only at a subset of the bond dimensions.
    }
    \label{fig:sweep-time}
\end{figure*}

To demonstrate the end-to-end performance of our package, we compare its time-to-solution with the published timings of Menczer and Legeza~\cite{Menczer_2024_DGX} and with our own benchmarks of FOCUS, exa-DMRG and CheMPS2, the latter being the fastest CPU-based library in our measurements.
The results are depicted in Fig.~\ref{fig:sweep-time}.
Menczer and Legeza only report their ``Diag time''~\cite{Menczer_2024_DGX}, the time spent in the diagonalization, including host--device transfers, summed over seven sweeps, from which we obtain the average time per sweep.
For VibeMaquis, we report both the Davidson and total sweep times, whose gap narrows with increasing bond dimension as the Davidson solver takes a growing share of the runtime, reaching over 60\% and 80\% of the sweep time at the largest bond dimension for N$_2$ and the two FeMoco systems, respectively.
For FOCUS and CheMPS2, we report the total sweep times.
On the same four GH200 GPUs, VibeMaquis completes a sweep 2--7 times faster than FOCUS for the subset of points measured, with the gap widening as the bond dimension grows.
Relative to the diagonalization timings reported by Menczer and Legeza, Vibemaquis achieves a speedup of 1.8–9.9 using half as many GPUs.
Against CheMPS2 running on 1024 CPU cores, the speedup grows steadily with the bond dimension, from a factor of 1–3 at $D=512$ to 21.6 for FeMoco CAS(54e, 54o) at $D=4096$.
Compared with exa-DMRG, we are almost always twice as fast, with the performance gap widening for the largest active space (FeMoco CAS(113e, 76o)), reaching a speedup of over 9 at the largest bond dimension.

\subsection{Broader Implications}

Our experience with VibeMaquis offers insights that extend beyond this particular implementation.
Although the agents generated the entire codebase, the initial fully autonomous development process led to bloated and, more importantly, incorrect code.
Critical steps still required domain expertise, including having the agents rederive the SU(2) algebra and carefully verifying that derivation before any code was built on it, imposing design constraints on the GPU engine, and validating numerical results against reference energies.
Human effort therefore shifted from writing code to defining requirements, guiding architectural decisions, and ensuring correctness.

As agents reduce the effort required to reproduce a package's functionality, the relative importance of resources that establish its reliability may increase, including validated reference implementations, test suites, benchmark sets, and well-defined interfaces and file formats~\cite{Krylov_2018,Lehtola_2023}.
At the same time, agents make it easy for every researcher to maintain their own fork of a package rather than upstreaming their improvements, potentially fragmenting existing communities that have long worked within a shared software ecosystem.
The recent translation of Libxc shows that the opposite is also possible, with agent-generated work absorbed into a community package and strengthening it.
Agents also make interoperability between packages much easier.
Transferring quantities such as orbitals or RDMs between programs can be extremely challenging due to differences in conventions and file formats, which are often poorly documented. Several dedicated conversion tools~\cite{OBoyle_2008,Berquist_2024,Smith_2021_QCArchive,Verstraelen_2021,Posenitskiy_2023,Zou_MOKIT} have been developed to alleviate this burden.
However, agents can now do it in a matter of minutes.
They are also super helpful in building interfaces between two programs, a task that required substantial development effort in the past.
Closed-source packages face a different challenge: much of their core functionality is documented in the scientific literature, and the reduced cost of reimplementing published methods may threaten business models built around proprietary implementations of published methods.

Finally, the role of implementation in research is changing.
An efficient implementation of a method no longer needs to make up the bulk of a doctoral thesis, and it is not yet entirely clear what will take its place.
How doctoral training should adapt, and which problems remain the most worthwhile to pursue once implementation is no longer the limiting factor, are questions the community will need to answer. 
Our experience with agentic development and our general understanding of theoretical chemistry suggest that, for the time being, researchers with a firm grasp of the fundamental concepts and their subtleties retain a considerable advantage in guiding AI-driven software development.
The fully autonomous development of complex quantum chemical software based solely on the specification of a chemical problem will likely require AI tools to mature much further.

Pressures also apply to scientific publishing.
As preprint servers and journals already face a surge in agent-assisted submissions, software development may also become faster than the peer-review process.
While peer review with several rounds of revision typically takes months, an agent-developed program can change substantially within weeks.
It is not unlikely that VibeMaquis may have changed considerably by the time this article is published.

Agents may also change how scientific papers are read, and, as a result, written.
If agents can tailor their explanations of a paper to individual readers and reliably reconstruct missing steps, the role of the paper as a medium of scientific communication shifts.
Early efforts already explore this direction by turning published papers into interactive agents that can answer questions and execute the underlying code~\cite{Miao_2026}.

\section{Conclusions}\label{sec:conclusion}

In this work, we presented VibeMaquis, a spin-adapted multi-GPU DMRG program for quantum chemistry developed entirely by AI coding agents under the guidance of a domain expert.
The application of the effective Hamiltonian is organized into three stages of pointer-batched matrix multiplications using the vendor BLAS library, enabling efficient GPU utilization despite the small size of the individual matrices.
The computational workload is distributed statically across GPUs by partitioning the operators into ranges with approximately equal FLOP counts once per bond.
During the Davidson iterations, each GPU accesses only its local operator data, while the GEMMs are captured once in CUDA graphs and subsequently replayed.
The Davidson vectors and renormalized boundary operators remain resident on the GPUs, with the boundary operators required for the reverse sweep transferred asynchronously to host memory or disk.

On a single node with four GH200 GPUs, the Davidson solver reaches a parallel efficiency of 90\%, and the best bonds sustain over 28 TFLOPs/GPU, corresponding to 55--67\% of the measured peak FLOP rate of the hardware.
Since the Davidson solver accounts for an increasing fraction of the sweep time at larger bond dimensions, the benefits of GPU acceleration also become more pronounced.
On the largest chemical system tested, VibeMaquis completes a sweep almost 10 times faster than other GPU-accelerated DMRG implementations ---although these implementations seem to be more tailored to distributed computation---and up to 21.6 times faster than a CPU implementation on 1024 CPU cores.
To our knowledge, this makes VibeMaquis the fastest DMRG program for quantum chemistry available today.

Although preliminary support for multi-node execution is available in VibeMaquis, this mode is poorly optimized so far, and, therefore, the benchmarks in this study have been restricted to single-node execution.
Our next steps are to optimize the multi-node distribution and to add support for AMD GPUs.
We also plan to port the methods developed by our group and already available in QCMaquis~\cite{Szenes_2025} to VibeMaquis, such as relativistic ~\cite{Knecht_2014,Battaglia_2018}, excited-state methods~\cite{Baiardi_2019b,Baiardi_2022}, time-dependent ~\cite{Baiardi_2019,Baiardi_2021}, vibrational~\cite{Baiardi_2017,Glaser_2023} and vibronic~\cite{Barandun_2026}, and nuclear-electronic DMRG~\cite{Muolo_2020,Feldmann_2022}.

More broadly, VibeMaquis shows that AI agents can now write complex software of this scope within months rather than years.
Human effort was directed primarily toward defining the problem, interpreting performance measurements, and validating numerical results rather than writing code.
Although the implications for research software in theoretical chemistry are far-reaching, domain expertise and rigorous validation will remain central to its development.

\begin{acknowledgments}
M.R. and K.S. gratefully acknowledge financial support from the Swiss National Science Foundation (grant no. 200021\_219616).
This work was supported by a grant from the Swiss National Supercomputing Centre (CSCS), which provided access to the Alps system.
\end{acknowledgments}

\section*{Use of Artificial Intelligence}
All source code of VibeMaquis, including its tests, benchmarking tools, and build system, was written by AI agents, as described in Sec.~\ref{sec:methods}.
The agents were based on models from OpenAI (GPT-5.5, GPT-5.6, GPT-6, and GPT-6.1), used through the Pi and Codex harnesses, and from Anthropic (Claude Opus 5.5), used through Claude Code, with minor contributions from other models.
The figures and the scripts that generate them were also produced by AI agents, and AI agents drafted or edited parts of the manuscript text.
The authors directed this work, reviewed and validated all results, and take full responsibility for the content of this article.

\section*{Data and Software Availability}
The VibeMaquis source code is available free of charge under a permissive license on GitHub at \url{https://github.com/qcscine/vibemaquis}.
The integrals of the benchmark systems were taken from the sources cited in Table~\ref{tab:systems}.

%

\end{document}